# The Abbe limit and optical super-resolution

**Aleksei Zheltikov**
*Texas A&M University, College Station, TX 77843*

**The celebrated Abbe limit constrains the spatial-frequency passband of diffraction-limited imaging systems, but does not by itself set a universal lower bound on spatial resolution. Here, we show that, for a broad class of archetypal imaging settings, the lower bound on spatial resolution can be expressed in a common, physically insightful form as a product of the Abbe length $D = \lambda/(2\ \mathrm{NA})$, where $\lambda$ is the radiation wavelength and NA is the numerical aperture of the imaging system, and an inverse-sine function of a dimensionless scaling parameter that depends on the spatial distribution and individual brightness of imaged objects, imaging protocols and resources, statistics of noise, and desired imaging confidence. This solution provides means to quantify super-resolution and identify resources needed for super-resolving imaging. Our analysis establishes the role of the Abbe limit as an important, yet not the only factor behind spatial resolution, offering a quantitative framework for assessing the extent to which the Abbe limit can be surpassed in a given imaging setting.**

In his seminal 1873–1882 papers [1–3], Abbe has examined the diffraction of light of wavelength $\lambda$ by a periodic structure and demonstrated that the smallest period of such a structure that can still be resolved by an optical instrument with a numerical aperture NA is $D = \lambda/(2\ \mathrm{NA})$. A similar relation was independently derived by Helmholtz [4]. Rayleigh, in his 1896 study [5], has reproduced the Abbe–Helmholtz result, identified its limitations as the limit of spatial resolution, and questioned its literal, noncritical extension to objects other than infinite periodic structures. This critical approach to the Abbe limit as a universal lower bound on spatial resolution has been further developed and built upon in extensive subsequent studies [6–13]. Several powerful optical technologies enabling spatial resolution well beyond the Abbe limit have been demonstrated as early as the 1960s–1990s [14–17]. The most significant latest breakthroughs in super-resolving optical imaging include single-molecule optical spectroscopy [18, 19], imaging based on reversible photoswitching in fluorescent proteins [20, 21], stimulated emission depletion microscopy [22, 23], photoactivated localization microscopy [24], and stochastic optical reconstruction microscopy [25].

The Abbe length $D = \lambda/(2\ \mathrm{NA})$, whose physical significance is now well understood in terms of the spatial-frequency bandwidth of diffraction-limited optical imaging systems [26], remains a canonical benchmark in high-resolution microscopy. Here, we revisit the status of the Abbe limit in optical physics. We show that, for a broad class of imaging settings, the lower bound on spatial resolution can be expressed in a physically insightful analytical form as the product of the Abbe length $D$ and a normalized inverse-sine function, $(2/\pi)\arcsin\xi$, of a dimensionless scaling parameter $\xi$ that depends on the spatial distribution and individual intensities of the emitters, measurement protocols, imaging resources, noise statistics, and desired reconstruction confidence. Our analysis thus identifies the Abbe length as the natural spatial scale of optical resolution and provides a quantitative framework for assessing the extent to which this scale can be surpassed under given imaging conditions.

We consider $K \geq 2$ mutually incoherent point emitters whose positions $\mathbf{r}_j$, $j = 1, ..., K$, in the object plane and individual fluorescence powers are unknown. For a given maximum excitation intensity $I_0$ and total acquisition time $T$, we seek to determine how small, relative to the Abbe length $D$, the minimum interemitter distance $d = \min_{i \neq j} |\mathbf{r}_i - \mathbf{r}_j|$ can be if the positions of all $K$ emitters are to be retrieved to within a prescribed fraction of $d$ with a given confidence level.

We let $P_j$ be the fluorescence power of the $j$th emitter at the excitation intensity $I_0$ and $\eta$ the fluorescence collection efficiency. We denote by $A_m(\mathbf{r}_j)$ the fraction of the maximum available fluorescence energy $\eta P_j T$ collected in the $m$th measurement, $m = 1, ..., M$. Depending on the imaging technique, $m$ may stand for a detector pixel, as in wide-field microscopy, position of a focused excitation beam, as in laser-scanning microscopy, an illumination pattern, as in single-pixel microscopy, or a combination of an illumination pattern and a detector pixel, as in structured illumination microscopy. Conservation of optical power and the constraints on the excitation intensity and acquisition time require that $A_m(\mathbf{r}) \geq 0$ and $\sum_{m=1}^{M} A_m(\mathbf{r}) \leq 1$.

The mean number of photoelectrons generated by the fluorescence signal in the $m$th measurement is $T s_m$, with $s_m = S \sum_{j=1}^{K} p_j A_m(\mathbf{r}_j)$, where $P = \sum_{j=1}^{K} P_j$, $p_j = P_j/P$, $S = \kappa \eta P$, and $\kappa$ is the mean number of photoelectrons generated per unit incident optical energy. Diffraction confines the spatial-frequency spectra of the response functions $A_m(\mathbf{r})$ to $|\mathbf{k}| \leq \Omega$. We denote the spatial period corresponding to the cutoff frequency $\Omega$ by $D_\Omega = 2\pi/\Omega$. For uniform illumination, this bandwidth is determined by the detection optics, $\Omega = 4\pi\ \mathrm{NA}/\lambda = 2\pi/D$, yielding $D_\Omega = D$. For spatially structured excitation, the bandwidth depends on both the illumination and detection optics and can exceed $2\pi/D$, resulting in $D_\Omega < D$.

For Poissonian photodetection statistics, the measured signals $Y_m$ are independent Poisson random variables with mean values $T(s_m + b_m)$, where $T b_m$ is the mean number of background photoelectrons in the $m$th measurement. With $\hat{\mathbf{r}}_j$ being the estimates of the emitter positions retrieved from the set of measurements $\{Y_m\}_{m=1}^{M}$, all $K$ emitters are resolved with a relative accuracy $\delta$, $0 < \delta < 1/2$, and a confidence level $1 - \epsilon$ if

$$\Pr\left[\min_{\pi \in \mathfrak{S}_K} \max_{1 \leq j \leq K} \left|\hat{\mathbf{r}}_{\pi(j)} - \mathbf{r}_j\right| \leq \delta d\right] \geq 1 - \epsilon, \tag{1}$$

where the minimization over the set $\mathfrak{S}_K$ of all $K!$ permutations accounts for the arbitrariness in labeling the emitters. For given $I_0$ and $T$, we define the spatial resolution limit $d_{\min}$ as the infimum of the distances $d_0$ for which one and the same reconstruction procedure satisfies Eq. (1) for all configurations of emitters with $d \geq d_0$ within a prescribed field of view.

To derive a lower bound on $d_{\min}$, consider two competing configurations of $K$ emitters, $\mathcal{C}_\pm = \left\{\left(\mathbf{r}_j^\pm, p_j^\pm\right)\right\}_{j=1}^{K}$, with the same total fluorescence power $P$ and the same minimum interemitter distance $d$. Let the positions of the emitters in these two configurations be chosen such that $\min_{\pi \in \mathfrak{S}_K} \max_j \left|\mathbf{r}_j^+ - \mathbf{r}_{\pi(j)}^-\right| > 2\delta d$.

Under this condition, no single set of reconstructed emitter positions can satisfy the accuracy requirement of Eq. (1) for both configurations. Consequently, any reconstruction procedure meeting the resolution criterion of Eq. (1) must be capable of discriminating between $\mathcal{C}_+$ and $\mathcal{C}_-$ with an error probability no greater than $\epsilon$. The ability to discriminate between these configurations is determined by the differences

$$\Delta s_m = s_m^+ - s_m^- = S \sum_{j=1}^{K} \left[ p_j^+ A_m\left(\mathbf{r}_j^+\right) - p_j^- A_m\left(\mathbf{r}_j^-\right) \right]$$

relative to the noise in the measured signals. If, for a given $d$, the emitter positions and individual fluorescence powers can be chosen such that this condition is satisfied, yet the two configurations cannot be discriminated with the required confidence, then $d_{\min} \geq d$. The problem of establishing a lower bound on spatial resolution is thus formulated in terms of distinguishability of two competing configurations of emitters whose optical signals are rendered nearly identical by diffraction.

To construct such a pair of configurations, we consider $2K$ equidistant points $\mathbf{r}_l = \mathbf{r}_0 + lh\mathbf{e}$, $l = 0, ..., 2K - 1$, along an arbitrary direction specified by a unit vector $\mathbf{e}$ in the object plane, with $h = d/2$. With $K$ emitters placed at odd-numbered points in $\mathcal{C}_+$ and at even-numbered points in $\mathcal{C}_-$ [Fig. 1(a)],

$$\mathbf{r}_j^\pm = \mathbf{r}_0 + l_j^\pm h\mathbf{e}, \quad p_j^\pm = \frac{n!}{2^{n-1} l_j^\pm! \left(n - l_j^\pm\right)!}, \tag{2}$$

where $l_j^+ = 2j - 1$, $l_j^- = 2j - 2$ (see, e.g., [27]), $n = 2K - 1$, and $j = 1, ..., K$. Both configurations have the same minimum interemitter distance $d$, the same total fluorescence power $P$, and the same set of individual fluorescence powers arranged in reverse order [Fig. 1(a)]. The minimum matching distance between the two sets of emitter positions is now $d/2$, which exceeds $2\delta d$ for $\delta < 1/4$. Substituting Eq. (2) into the expression for $\Delta s_m$ gives

$$\begin{aligned} \Delta s_m &= \frac{Sn!}{2^{n-1}} \sum_{l=0}^{n} \frac{(-1)^{n-l}}{l!(n-l)!} A_m(\mathbf{r}_0 + lh\mathbf{e}) \\ &= \frac{S}{2^{n-1}} \Delta_h^n f_m(0), \end{aligned}$$

where $f_m(x) = A_m(\mathbf{r}_0 + x\mathbf{e}) - 1/2$ and $\Delta_h^n$ is the $n$th-order finite-difference operator, with $\Delta_h f(x) = f(x + h) - f(x)$. Since $f_m(x)$ is bandlimited to $|k| \leq \Omega$, Bernstein's inequality for finite differences [28] gives $\|\Delta_h^n f_m\|_\infty \leq [2\sin(\Omega h/2)]^n \|f_m\|_\infty$ for $\Omega h \leq \pi$.

Because $0 \leq A_m(\mathbf{r}) \leq 1$, combining $\|f_m\|_\infty \leq 1/2$ and $h = d/2$ gives

$$|\Delta s_m| \leq Su^n, \quad u = \sin\left(\frac{\pi d}{2D_\Omega}\right), \quad 0 < d \leq D_\Omega. \tag{3}$$

Thus, for $d \ll D_\Omega$, the difference between the optical signals produced by two competing configurations in each measurement decreases at least as rapidly as $(d/D_\Omega)^{2K-1}$. In Fig. 1(b), we present the intensity profiles of such optical signals in wide-field fluorescence images for the two emitter configurations shown in Fig. 1(a) with $d = 0.3D$. As is readily seen from Fig. 1(b), wide-field images of the interlaced configurations of emitters in Fig. 1(a) with $d = 0.3D$ are nearly indistinguishable even for two emitters because the difference between their spatial spectra is very small within the optical passband of the imaging system [dashed line in Fig. 1(c)]. However, suitably phased measurement functions $A_{1,2}(x) = [1 \pm \sin(\Omega x)]/2$ (inset in Fig. 1(d)) do attain the upper bound of Eq. (3) [Fig. 1(d)], showing that this upper bound is sharp.

For an arbitrary subset $\mathcal{J}$ of the $M$ measurements, we thus have $0 \leq A_{\mathcal{J}}(\mathbf{r}) = \sum_{m \in \mathcal{J}} A_m(\mathbf{r}) \leq \sum_{m=1}^{M} A_m(\mathbf{r}) \leq 1$. Since the spatial-frequency bandwidth of $A_{\mathcal{J}}(\mathbf{r})$ is limited by the same cutoff frequency $\Omega$ as that of the individual response functions $A_m(\mathbf{r})$, the derivation of Eq. (3) applies equally well to the sum of the signals over any subset of measurements, yielding $\left|\sum_{m \in \mathcal{J}} \Delta s_m\right| \leq Su^n$. Choosing, in succession, $\mathcal{J} = \mathcal{J}_+$ and $\mathcal{J} = \mathcal{J}_-$, where $\mathcal{J}_+$ and $\mathcal{J}_-$ are the sets of measurements for which $\Delta s_m > 0$ and $\Delta s_m < 0$, respectively, we find

$$\sum_{m=1}^{M} |\Delta s_m| = \sum_{m \in \mathcal{J}_+} \Delta s_m - \sum_{m \in \mathcal{J}_-} \Delta s_m \leq 2Su^n.$$

Introducing the signal difference vector $\Delta\mathbf{s} = (\Delta s_1, ..., \Delta s_M)$ and combining this inequality with Eq. (3), we obtain, for any $1 \leq q < \infty$,

$$\|\Delta\mathbf{s}\|_q^q = \sum_{m=1}^{M} |\Delta s_m|^q \leq \|\Delta\mathbf{s}\|_\infty^{q-1} \|\Delta\mathbf{s}\|_1 \leq 2(Su^n)^q,$$

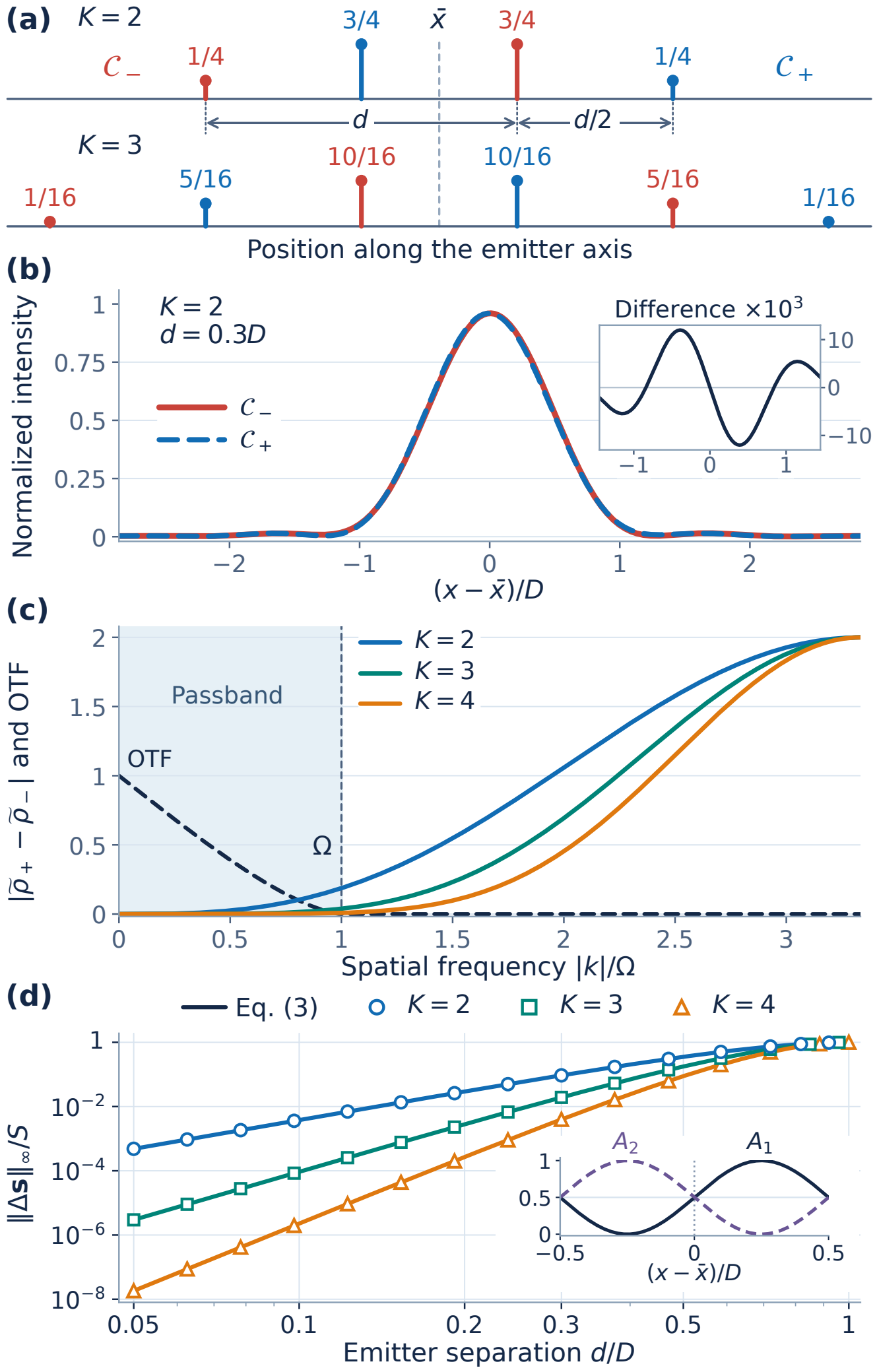

**Fig. 1.** (a) Competing configurations $\mathcal{C}_-$ (red) and $\mathcal{C}_+$ (blue) of $K = 2$ and 3 point emitters with identical total optical powers and power-weighted centroids $\overline{x}$. Numbers indicate the fractional optical powers of individual emitters. (b) Normalized intensity profiles of the wide-field fluorescence images of the two-emitter configurations for $d = 0.3D$. The inset shows the difference between the two profiles magnified by a factor of $10^3$. (c) Absolute difference between the normalized spatial Fourier transforms of the competing emitter distributions for $K = 2, 3$, and 4 and $d = 0.3D$. The dashed line shows the optical transfer function (OTF) of an aberration-free imaging system with a uniformly illuminated circular pupil. Shading indicates the spatial-frequency passband. (d) Maximum normalized signal difference for the competing configurations of $K = 2, 3$, and 4 emitters as a function of the normalized interemitter distance $d/D$: (solid lines) analytical upper bounds of Eq. (3); (symbols) numerical simulations for measurement functions $A_{1,2}(x) = [1 \pm \sin(2\pi x/D)]/2$, shown in the inset, for emitter configurations centered at $\overline{x} = 0$.

yielding a general upper bound on the $q$th norm of the signal difference vector,

$$\|\Delta \mathbf{s}\|_q \leq 2^{1/q} S u^n, \qquad 1 \leq q \leq \infty. \tag{4}$$

As an important result, the upper bound in Eq. (4) is independent of the number $M$ of measurements. For a given maximum excitation intensity, fluorescence collection efficiency, and total acquisition time, increasing the number of detector pixels, scanning positions, or illumination patterns does not increase the maximum detected fluorescence energy. Eq. (4) thus expresses two fundamental physical constraints on optical imaging, originating from diffraction and conservation of optical power, and holds irrespective of the statistical properties of noise.

*Bounded additive noise.* Let us first consider the case of bounded additive noise. Normalizing the measured signals and the additive noise by the total acquisition time $T$, we write $\mathbf{Y}/T = \mathbf{s} + \boldsymbol{\nu}$, $\|\boldsymbol{\nu}\|_q \leq B_q$, where $\mathbf{s} = (s_1, ..., s_M)$ and $\boldsymbol{\nu} = (\nu_1, ..., \nu_M)$. Two physically important cases of $q = 2$ and $q = \infty$ correspond to an upper bound imposed on the total noise, $\sum_{m=1}^{M} \nu_m^2 \leq B_2^2$, and on the noise in each individual measurement, $|\nu_m| \leq B_\infty$, respectively. Whenever $\|\Delta \mathbf{s}\|_q \leq 2B_q$, the two admissible noise realizations $\boldsymbol{\nu}^{\pm} = \mp \Delta \mathbf{s}/2$ give rise to identical sets of measured signals for the two competing configurations, $\mathbf{s}^+ + \boldsymbol{\nu}^+ = \mathbf{s}^- + \boldsymbol{\nu}^- = (\mathbf{s}^+ + \mathbf{s}^-)/2$, precluding their discrimination with a guaranteed confidence level exceeding $1/2$. Consequently, a necessary condition for the resolution criterion of Eq. (1) to be satisfied for all admissible noise realizations follows from Eq. (4), $2B_q < \|\Delta \mathbf{s}\|_q \leq 2^{1/q} S u^n$.

Solving this inequality for $d$, we arrive at the lower bound on spatial resolution

$$d_{\min} \geq \frac{2D_\Omega}{\pi} \arcsin \xi_q, \qquad \xi_q = \left( \frac{2^{1-1/q} B_q}{S} \right)^{1/n}. \tag{5}$$

In particular, for $q = 2$ and $q = \infty$, the dimensionless scaling parameters $\xi_q$ are given by $\xi_2 = \left( \sqrt{2} B_2/S \right)^{1/n}$ and $\xi_\infty = (2B_\infty/S)^{1/n}$.

*Independent additive Gaussian noise.* We next consider independent additive Gaussian noise, $\nu_m \sim \mathcal{N}(0, \sigma^2)$, with zero mean and a common variance $\sigma^2$ of the noise contributions normalized by the total acquisition time $T$. For the two competing configurations of Eq. (2), the probability distributions of the measured signal rates are now two $M$-dimensional Gaussians with identical covariance matrices and centers separated by a distance $\|\Delta \mathbf{s}\|_2$ in the measurement space. Assuming equal prior probabilities of the two configurations, the minimum probability of an erroneous decision is achieved by assigning the measured signal vector to the nearest of the two centers. Projecting the two Gaussian distributions onto the straight line connecting their centers, we find that this probability is given by $P_{\text{err}}^{\min} = \frac{1}{2} \operatorname{erfc}\left[ \|\Delta \mathbf{s}\|_2 / \left( 2\sqrt{2}\sigma \right) \right]$.

Since the resolution criterion of Eq. (1) requires that $P_{\text{err}}^{\min} \leq \epsilon$, a necessary condition for resolving all $K$ emitters with a confidence level $1 - \epsilon$ follows from this expression and Eq. (4), $2\sigma z_\epsilon \leq \|\Delta \mathbf{s}\|_2 \leq \sqrt{2} S u^n$, where $z_\epsilon = \sqrt{2} \operatorname{erfc}^{-1}(2\epsilon)$, $0 < \epsilon < 1/2$. Solving this inequality for $d$, we obtain

$$d_{\min} \geq \frac{2D_\Omega}{\pi} \arcsin \xi_{\text{G}}, \qquad \xi_{\text{G}} = \left( \frac{\sqrt{2}\sigma z_\epsilon}{S} \right)^{1/n}. \tag{6}$$

Remarkably, the resolution bound for independent Gaussian noise is formally identical to that for bounded total additive noise [Eq. (5) with $q = 2$] upon replacing $B_2$ with $\sigma z_\epsilon$. The latter quantity has a transparent physical meaning as the magnitude of the noise fluctuation along the direction connecting the centers of the two Gaussian distributions in the measurement space that is exceeded with a one-sided probability $\epsilon$.

*Poissonian photon shot noise.* We now turn to the case of Poissonian photon shot noise in the presence of an arbitrary background. For the two competing configurations of Eq. (2), the numbers of photoelectrons $Y_m$ registered in the individual measurements are statistically independent Poisson random variables with mean values $T(s_m^{\pm} + b_m)$, where $Tb_m$ is the mean number of background photoelectrons registered in the $m$th measurement, assumed to be the same for both configurations. Denoting the joint probability distributions of the photoelectron counts $\mathbf{Y} = (Y_1, ..., Y_M)$ by $\mathcal{P}_{\pm}(\mathbf{Y})$, we find that the overlap of these distributions, as quantified by the Bhattacharyya coefficient, is given by

$$\mathcal{B} = \sum_{\mathbf{Y}} \sqrt{\mathcal{P}_+(\mathbf{Y}) \mathcal{P}_-(\mathbf{Y})} = \exp\left[ -(T/2) \sum_{m=1}^{M} g_m \right],$$

where $g_m = \left( \sqrt{s_m^+ + b_m} - \sqrt{s_m^- + b_m} \right)^2$.

For equal prior probabilities of the two configurations, the minimum probability of an erroneous decision can be bounded from below using the Cauchy–Schwarz inequality,

$$P_{\text{err}}^{\min} = \frac{1}{2} \left[ 1 - \frac{1}{2} \sum_{\mathbf{Y}} |\mathcal{P}_+ - \mathcal{P}_-| \right] \geq \frac{1}{2} \left( 1 - \sqrt{1 - \mathcal{B}^2} \right).$$

Consequently, the requirement $P_{\text{err}}^{\min} \leq \epsilon$ imposes the necessary condition

$$T \sum_{m=1}^{M} g_m \geq C_\epsilon, \qquad C_\epsilon = -\ln[4\epsilon(1 - \epsilon)]. \tag{7}$$

Let $b = \min_m b_m$, $X = S u^n$, and $F(x) = \left( \sqrt{b + x} - \sqrt{b} \right)^2$. Since both $s_m^+$ and $s_m^-$ are nonnegative, $g_m \leq F(|\Delta s_m|) \leq (|\Delta s_m|/X) F(X)$, the last inequality following from the convexity of $F$, with $F(0) = 0$, and the inequality $0 \leq |\Delta s_m| \leq X$. Summing this inequality over all $M$ measurements and using Eq. (4) with $q = 1$, we obtain $\sum_{m=1}^{M} g_m \leq (\|\Delta \mathbf{s}\|_1/X) F(X) \leq 2F(X)$. Equation (7) then requires $2T \left( \sqrt{b + S u^n} - \sqrt{b} \right)^2 \geq C_\epsilon$.

Solving this inequality for $d$, we recover the universal functional form of the resolution bounds of Eqs. (5) and (6),

$$d_{\min} \geq \frac{2D_\Omega}{\pi} \arcsin \xi_{\text{P}}, \quad \xi_{\text{P}} = \left[ \frac{C_\epsilon}{2ST} + \sqrt{\frac{2bC_\epsilon}{S^2 T}} \right]^{1/n}. \tag{8}$$

Since $b = \min_m b_m$, the background-dependent term in Eq. (8) vanishes if at least one of the measurements is free of background, irrespective of the background levels in the remaining measurements.

Equation (8) reveals a qualitative difference between the acquisition-time dependences of the resolution bounds in the absence of background and in the regime of predominant background noise. Indeed, in the former case, setting $b_m = 0$ for all $m$, we find $\xi_{\text{P}} = [C_\epsilon/(2ST)]^{1/n}$. In the opposite limit, where $bT \gg C_\epsilon$, Eq. (8) yields, to leading order, $\xi_{\text{P}} \simeq \left[ 2bC_\epsilon/(S^2 T) \right]^{1/(2n)}$.

Of particular interest for super-resolving optical imaging is the dependence of the total acquisition time required to achieve a prescribed spatial resolution on the ratio $D_\Omega/d$. For Poissonian signals, the necessary condition on $T$ is $T \geq C_\epsilon / \left[ 2 \left( \sqrt{b + S u^n} - \sqrt{b} \right)^2 \right]$. In the super-resolution regime, $d \ll D_\Omega$, this lower bound $T_{\text{lb}}$ on the acquisition time reduces to $T_{\text{lb}} \simeq \frac{C_\epsilon}{2S} \left( \frac{2D_\Omega}{\pi d} \right)^n$ for $b = 0$ and $T_{\text{lb}} \simeq \frac{2bC_\epsilon}{S^2} \left( \frac{2D_\Omega}{\pi d} \right)^{2n}$ for $b \gg S u^n$.

Thus, for two emitters, the lower bound on the acquisition time required to achieve a prescribed spatial resolution increases as $d^{-3}$ in the absence of background and as $d^{-6}$ in the regime of predominant background noise, provided that $S$, $b$, and $\Omega$ remain unchanged.

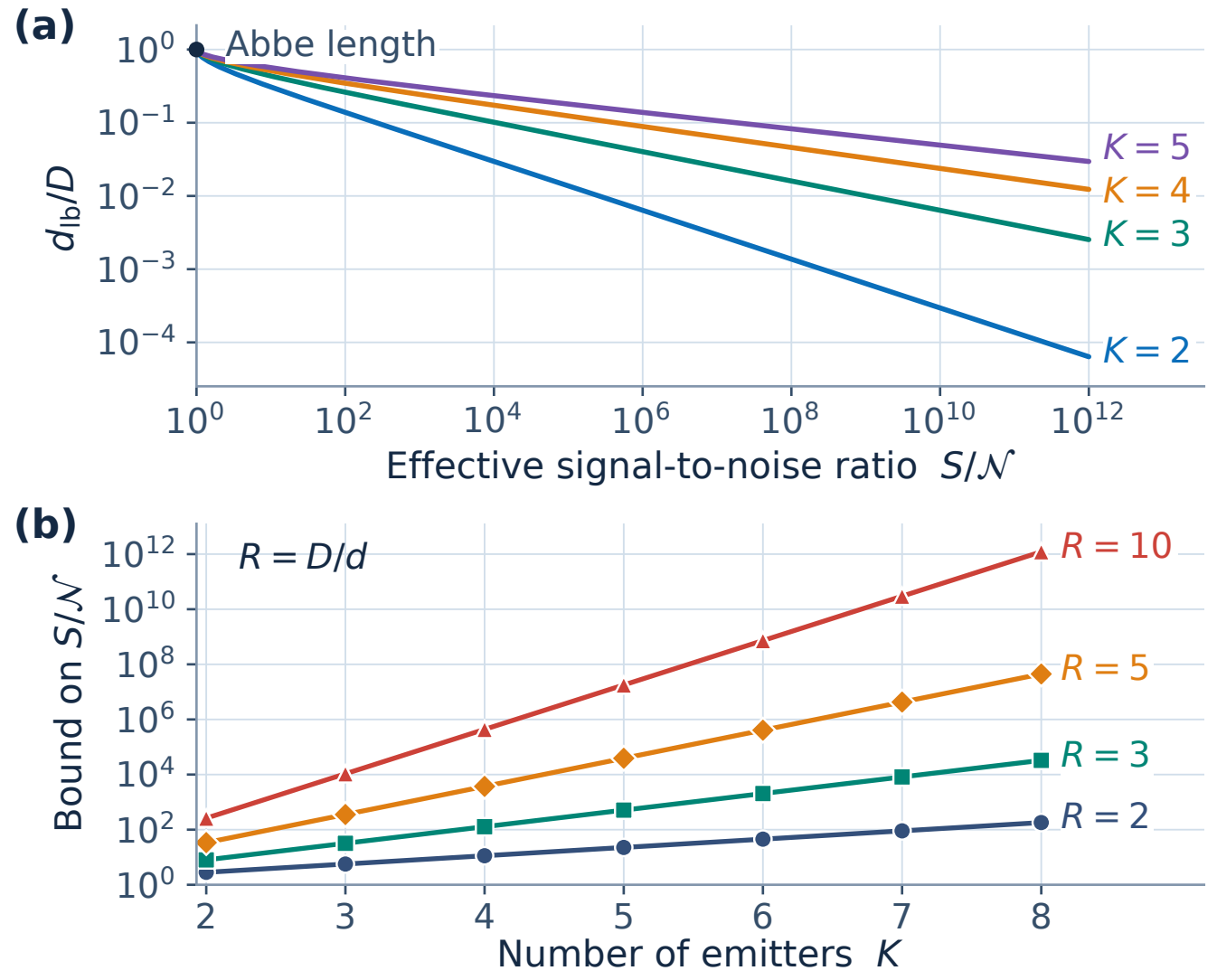

**Fig. 2.** (a) Lower bound on the resolvable emitter separation normalized to the Abbe length $D = \lambda/(2\ \mathrm{NA})$, $d_{\mathrm{lb}}/D = (2/\pi)\arcsin \xi$, as a function of the effective signal-to-noise ratio $S/\mathcal{N}$ for $K = 2$–$5$ emitters in conventional wide-field fluorescence microscopy. (b) Lower bound on the effective signal-to-noise ratio required to achieve a prescribed resolution improvement $R = D/d$ as a function of the number of emitters for $R = 2, 3, 5$, and $10$.

To summarize, despite the substantial differences in the physical nature and statistical properties of noise considered above, all the resolution bounds derived in Eqs. (5), (6), and (8) allow a common analytical representation,

$$d_{\min} \geq \frac{2D_\Omega}{\pi} \arcsin \xi, \qquad \xi = \left(\frac{\mathcal{N}}{S}\right)^{1/(2K-1)}, \tag{9}$$

where $\mathcal{N}$ is a characteristic signal rate determined by the noise statistics, measurement protocol, total acquisition time, and required reconstruction confidence. The inverse-sine representation applies for $0 \leq \xi \leq 1$. For $\xi > 1$, the necessary discrimination condition cannot be satisfied within the range $0 < d \leq D_\Omega$ considered in the derivation.

The unified bound for optical resolution as established in Eqs. (9) offers a physically insightful interpretation of the role of the Abbe limit in optical imaging. In wide-field fluorescence microscopy, the spatial-frequency bandwidth of the measurement functions is determined by the detection optics, yielding $D_\Omega = D$. For spatially structured excitation, this bandwidth can be increased beyond the cutoff frequency of the detection optics, reducing $D_\Omega$ below the Abbe length $D$. The extent to which the spatial scale $D_\Omega$ can be surpassed is governed by the dimensionless parameter $\xi$. For imaging techniques with $\xi \to 1$, the lower bound on spatial resolution approaches $D_\Omega$, showing that the spatial resolution of such imaging methods is bounded by the Abbe limit. In the opposite limit of $\xi \ll 1$, this bound becomes a small fraction of $D_\Omega$, scaling linearly with $\xi$ [Fig. 2(a)], thus enabling spatial resolution well within the Abbe limit.

**Funding.** Office of Science (DE-SC0024882).

**Acknowledgments.** This work was supported in part by the DOE Office of Science through the DOE Inertial Fusion Energy Science and Technology Accelerator Research (IFE-STAR) program (grant DE-SC0024882).

**Disclosures.** The author declares no conflicts of interest.

**Data availability.** The data underlying the results presented in this paper may be obtained from the author upon reasonable request.